\documentclass[aps,prx,reprint,superscriptaddress,longbibliography,nofootinbib,floatfix,raggedbottom]{revtex4-2}
\usepackage{graphicx}
\usepackage{amsmath,amssymb,bm}
\usepackage{booktabs}
\usepackage[colorlinks=true,linkcolor=blue!50!black,citecolor=blue!50!black,urlcolor=blue!50!black]{hyperref}
\usepackage{xcolor}

\newcommand{\Hs}{H^{*}}
\newcommand{\ket}[1]{|#1\rangle}
\newcommand{\avg}[1]{\langle #1\rangle}

\begin{document}

\title{Classical reproduction of quantum advantage experiments on thermalizing many-body dynamics}

\author{Youkang Wang}
\affiliation{The Hong Kong Polytechnic University, Hong Kong SAR, China}
\author{Xiao-Yong Wei}
\email[Corresponding author: ]{cs007.wei@polyu.edu.hk}
\affiliation{The Hong Kong Polytechnic University, Hong Kong SAR, China}
\author{Qing Li}
\affiliation{The Hong Kong Polytechnic University, Hong Kong SAR, China}

\begin{abstract}
A recent experiment on an IBM superconducting processor drove a Floquet Ising magnet on 51 and 74 qubits and, with error mitigation, measured its magnetization to percent-level precision, together with spin correlators, in a regime where leading classical simulations fail: tensor networks do not converge, and sparse Pauli-path simulations on the Fugaku supercomputer remain truncation dependent. The result was posted as a challenge to classical methods on the Quantum Advantage Tracker. These methods compute the time-evolved quantum state or the time-evolved observable, whose entanglement and operator spreading grow with time, so their cost becomes prohibitive at late times. We show that this computation is not needed for the quantities measured. At late times the processor is in a prethermal state, in which local observables take the values of a thermal (Gibbs) state of an effective Hamiltonian at the energy of the initial state, and such a state has short-range correlations that small patches capture. We turn this known physics into a classical algorithm without adjustable parameters. Running in less than one hour on a single GPU, it reproduces the measured magnetization to 0.016 and two correlators to 0.008, a 3\% to 4\% agreement, and exact patches of up to 34 qubits reproduce the oscillations about the prethermal plateau. The same method applies to other experiments. It reproduces two quenches on a 56-qubit trapped-ion processor, one within the device uncertainty and the other to 1.4 standard deviations, and, given the measured energy of each run, the long-ramp correlators of a 65-qubit analogue XY simulator. For the observables of these experiments, a quantum advantage is therefore not established, and experiments aiming at one in simulating dynamics should show that their data lie outside the window that equilibrium statistical mechanics determines.
\end{abstract}

\maketitle

\section{Introduction}
\label{sec:intro}

A central goal for current quantum processors is a quantum advantage: a computation of scientific or practical value that no classical computer can match. Simulating the dynamics of interacting many-body systems is a leading candidate~\cite{Daley2022}, because exact classical simulation costs grow exponentially with the number of qubits and approximate methods are limited by the entanglement that the dynamics generates. A growing number of experiments on 50 to more than 100 qubits report expectation values in regimes that they describe as beyond the reach of classical methods~\cite{Arute2019,Kim2023,King2025,Haghshenas2026,Qedma2026}, and the Quantum Advantage Tracker collects such claims together with classical attempts to reproduce them~\cite{Tracker}. Whether a claim stands is therefore decided by the best classical method that can be brought to bear on it~\cite{EisertPreskill2025}.

This work started from one such claim. Leviatan \emph{et al.}~\cite{Qedma2026} drove a Floquet Ising magnet on 51 and 74 qubits of an IBM Heron processor for up to 30 cycles and, with the QESEM error-mitigation protocol~\cite{Aharonov2025}, measured the magnetization to percent-level precision, together with two-point correlators. They report that belief-propagation tensor networks deviate from the data after about 12 to 16 cycles and that sparse Pauli-path simulations retaining about $10^{12}$ Pauli strings on the Fugaku supercomputer remain dependent on their truncation, conclude that error mitigation gives access to a regime that is not reliably reproduced classically, and invite classical challenges through the tracker. The two methods fail for the same reason. A tensor network represents the time-evolved state $\ket{\psi(t)}$, and its bond dimension has to grow exponentially with the entanglement, which increases with time until the state is entangled across the whole lattice. A Pauli-path simulation evolves the observable in the Heisenberg picture, $O(t)=U^{\dagger t}OU^{t}$, and the number of Pauli strings it needs grows exponentially as the operator spreads. Both try to reproduce the full dynamics, and late times on a large lattice, which the experiment is designed to reach, are where the full dynamics is most complex. Other classical responses to advantage claims, such as tensor networks with belief propagation~\cite{Tindall2024,Tindall2026}, Pauli propagation~\cite{Begusic2024,Rudolph2025}, matrix-product states with problem-specific rescaling~\cite{Mandra2025} and neural quantum states~\cite{Carleo2017}, improve the representation of the state or the operator but share this strategy and its limit.

We take a different route, which starts from a question about the physics instead of the numerics: do the quantities measured at late times depend on the details of the dynamics at all? Statistical mechanics says that they usually do not. In a closed interacting system, local observables relax to values fixed by a few conserved quantities, above all the energy~\cite{Rigol2008,DAlessio2016}, in the same way that the pressure of a gas is fixed by its temperature without following any molecule. A periodically driven system conserves no energy and eventually heats to infinite temperature~\cite{DAlessio2014,Lazarides2014}, but at high drive frequency it first settles into a long-lived prethermal state, described by a Gibbs ensemble of an effective, quasi-conserved Hamiltonian~\cite{Abanin2017,Kuwahara2016,Mori2016,Else2017,Ho2023}; such prethermal plateaus have been observed in cold atoms and spin systems~\cite{RubioAbadal2020,Peng2021}. If an experiment operates inside such a plateau, predicting its local observables is an equilibrium problem: find the effective Hamiltonian, find the energy the system carries, and evaluate the corresponding thermal state. This sidesteps the obstacle above. The entanglement of $\ket{\psi(t)}$ does not matter, because a local observable depends only on the reduced density matrix of a small region, and in a Gibbs state at moderate temperature that reduced density matrix has short-range correlations and can be computed on small patches of the lattice. Neither the evolved state nor the evolved operator is ever constructed.

The idea that late-time observables are thermal is not new. Equilibrium descriptions of quench dynamics underlie numerical linked-cluster expansions for quenches~\cite{Rigol2014} and Floquet heating~\cite{MallayyaRigol2019}, energy-matched quantum Monte Carlo for late-time observables after static quenches~\cite{Katschke2026}, and tensor-network methods that exploit thermalization~\cite{Wille2026}. Several of the experiments discussed here also show a Gibbs value as a reference: the Floquet experiment above uses the Gibbs magnetization of a fourth-order effective Hamiltonian as the level about which its oscillations occur (0.410, against late-cycle data near 0.367)~\cite{Qedma2026}, and the Quantinuum experiment compares with a Gibbs ensemble of a second-order effective Hamiltonian~\cite{Haghshenas2026}, which for one of its two quenches gives 0.733 against the measured 0.631(11) (Sec.~\ref{sec:quantinuum}). Both references miss the data by several device standard deviations. What has been missing is a procedure that turns such reference values into quantitative predictions of the measured data: one without adjustable parameters, that accounts for the slow heating by which the data drift away from a static Gibbs value, that comes with an error budget validated independently of the device, and that states where it fails. We provide such a procedure and so turn the physics of prethermalization into a classical algorithm (Sec.~\ref{sec:protocol}).

On the IBM experiment, the algorithm reproduces the prethermal plateau of the magnetization and of two correlators on both lattices with no input from the device. Pooled over all 27 device points, the mean residuals are $-0.016$ in the magnetization and $-0.008$ and $+0.002$ in the correlators, an agreement of 4\% and 3\%. The calculation for both lattices takes less than one hour on a single GPU, and the thermal evaluation of each lattice takes a few minutes. For comparison, the tracker lists, for a single 16-cycle instance of the same circuit, a sparse Pauli-path simulation of 2.2 hours on 12\,288 Fugaku nodes and an error-mitigated measurement that used 1.7 hours of quantum-processor time~\cite{Tracker}. The same analysis shows that the offset between the static Gibbs reference of Ref.~\cite{Qedma2026} and the data is mostly caused by slow heating. The oscillations about the plateau, which Ref.~\cite{Qedma2026} presents as its main physical result and which no stationary Gibbs state can describe, are reproduced by exact dynamics of patches of up to 34 qubits that are converged in size ($\chi^2/\mathrm{pt}=1.25$ on the 51-qubit lattice). Exact periodic ladders give a thermodynamic-limit amplitude of $7.6$ to $10.2\times10^{-3}$, consistent with the extrapolation of $9.6\times10^{-3}$ in Ref.~\cite{Qedma2026}, and the decrease of the amplitude from 51 to 74 qubits follows from the smaller share of oscillating boundary sites on the larger lattice. We then apply the method unchanged to two further experiments that probe late-time local observables, a two-dimensional transverse-field Ising quench on the 56-qubit Quantinuum H2 trapped-ion processor~\cite{Haghshenas2026} and a 65-qubit analogue XY simulation on a Google superconducting processor~\cite{Andersen2025}, with the outcomes summarised in Table~\ref{tab:summary}.

We do not claim that equilibration makes local observables classically easy in general. The method applies only after local equilibration and while the energy is the only relevant slow quantity, rigorous results do not cover the temperatures involved, and worst-case counterexamples exist~\cite{Kashyap2025}. Our claim is specific: for these experiments and in these windows, the measured quantities follow from a fit-free thermodynamic calculation, so these data do not yet establish a quantum advantage. Conversely, the thermal prediction is a concrete classical baseline that future experiments aiming at an advantage in simulating dynamics can be required to beat.

The rest of the paper follows this logic. Section~\ref{sec:protocol} describes the approach, first the physical picture and then the four quantities that a prediction requires. Section~\ref{sec:ibm} applies it to the heavy-hex experiment in detail, including tests of every approximation that do not use device data and the oscillations about the plateau. Sections~\ref{sec:quantinuum} and \ref{sec:google} treat the trapped-ion and analogue experiments, and Sec.~\ref{sec:discussion} discusses why the method works, where it fails and what this implies for advantage experiments. Technical details are given in the Appendices.

\begin{table*}[t]
\caption{Summary of the three experiments and of the fit-free comparison. ``Device input'' lists what, if anything, is taken from the measured data; all other quantities are computed classically. The residuals are device minus prediction. Costs are wall-clock orders of magnitude on one to four GPUs or a CPU node.}
\label{tab:summary}
\begin{ruledtabular}
\begin{tabular}{p{2.6cm}p{3.0cm}p{3.1cm}p{1.8cm}p{4.6cm}p{1.6cm}}
Experiment & Observables, window & Classical method & Device input & Result & Cost \\
\hline
IBM/Qedma heavy-hex Floquet Ising, 51 and 74 qubits~\cite{Qedma2026} & $\avg{Z}$, $\avg{ZZ}_{d=2,3}$; cycles 13--30 & $\Hs$ (variational BCH-5) Gibbs + patch heating; typicality and NLCE & none & 27 points: mean residual $-0.016$ ($\avg{Z}$), $-0.008$ ($d=2$), $+0.002$ ($d=3$) & $<1$ GPU-h \\
same, oscillations & $M_{z=2}$, cycles 13--30 & exact statevector patches, $n\le 34$ & none & 51 q: $\chi^2/\mathrm{pt}=1.25$; 74 q: within $\sim2\sigma$ incl. truncation systematic & GPU-days \\
Quantinuum H2, $7\times8$ torus TFIM, 56 qubits~\cite{Haghshenas2026} & $Z_2$, Trotter steps $\ge 8$ & sign-reweighted CTQMC on $7\times8$, BCH orders 3--9, exact dynamics $N\le36$ & none & quench 2: $\chi^2/\mathrm{pt}=1.27$; quench 1: $0.650(8)$ vs $0.631(11)$ & hours \\
Google analogue XY, 65 qubits~\cite{Andersen2025} & $G(r)$, ramps $t_r\ge108$\,ns & SSE of full device $H$, canonical & energy $\varepsilon$ & $\chi^2/N = 0.7$--$2.9$ ($G(\sqrt2)$ to $G(3)$) & hours \\
\end{tabular}
\end{ruledtabular}
\end{table*}

\section{Approach: from prethermalization to a prediction}
\label{sec:protocol}

\begin{figure*}[t]
\includegraphics[width=\textwidth]{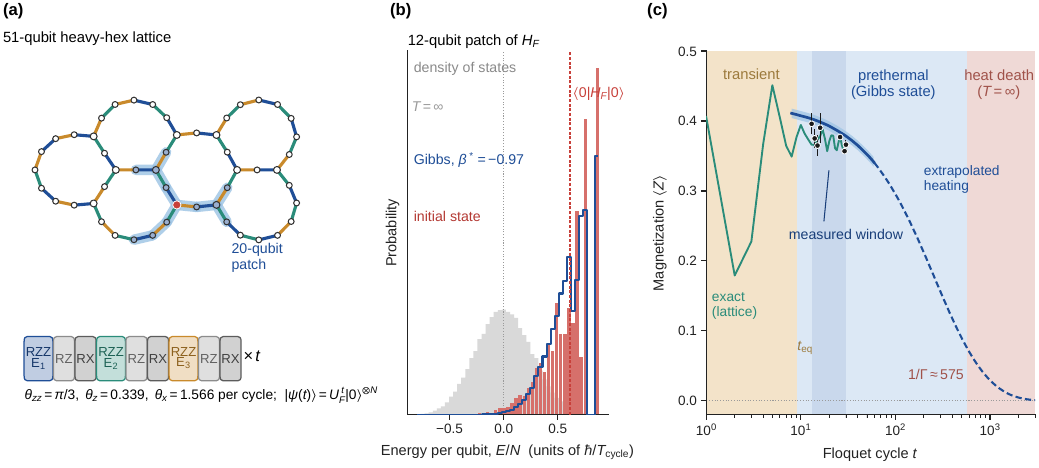}
\caption{Heavy-hex Floquet Ising circuit and its prethermal state. (a) 51-qubit lattice with the three edge colourings of a Floquet cycle and a 20-qubit patch used for thermal calculations; below, one cycle of the circuit. (b) Energy distribution of $\ket{0}^{\otimes N}$ in the spectrum of $H_F$ (12-qubit patch), the density of states, and the Gibbs distribution with the same mean energy, $\beta^*\approx-1$. (c) Three stages of the dynamics: transient (exact lattice dynamics, teal), prethermal equilibrium with slow heating (blue), and heat death at infinite temperature after several hundred cycles. Device data (black) lie in the prethermal window.}
\label{fig:setup}
\end{figure*}

\emph{Physical picture.} Consider a circuit $U_F$ applied $t$ times to a product state $\ket{\psi_0}$, or a continuous-time evolution with a slowly varying Hamiltonian, and a local observable $O$ measured at time $t$. The approach rests on the three stages of the dynamics sketched in Fig.~\ref{fig:setup}(c). After a short transient, local observables stop changing quickly, and every small region of the system looks like a region of a Gibbs state of a quasi-conserved effective Hamiltonian $\Hs$. This state is not exactly stationary: since $\Hs$ is conserved only approximately, the system slowly absorbs energy from the drive, and after many more cycles it reaches infinite temperature. In the middle stage, where the experiments take their data, a local observable is therefore fixed by the effective Hamiltonian and by the energy that the system carries at time $t$:
\begin{equation}
\avg{O}_t \simeq \frac{\mathrm{Tr}\,O\,e^{-\beta(t)\Hs}}{\mathrm{Tr}\,e^{-\beta(t)\Hs}}, \qquad
\avg{\Hs}_{\beta(t)} = E_0\,r(t),
\label{eq:main}
\end{equation}
where $E_0$ is the energy of the initial state and $r(t)$ the fraction of it that remains at time $t$. Equation~\eqref{eq:main} turns the prediction into four questions: which operator is quasi-conserved, how much energy the initial state carries, how fast that energy changes, and what the thermal expectation values on the full device lattice are. We answer each with a separate classical calculation that does not use the device data, as follows.

\emph{Which operator is conserved.} For a circuit, the natural candidate is the stroboscopic Hamiltonian $H_F$ defined by $U_F=e^{-iH_F}$. We obtain it as a series: we write each gate as $e^{-iA_j}$, merge mutually commuting gates into blocks and compute $\log U_F$ by the Baker--Campbell--Hausdorff (BCH) expansion with every block assigned degree one in a formal small parameter $\epsilon$, retaining all terms through total degree $k$ (``graded BCH''; Appendix~\ref{app:bch}). This gives $H_F^{(k)}$ order by order; the $\epsilon^{k+1}$ scaling of the truncation error was verified against matrix logarithms. Because the series is asymptotic, we also determine the best quasi-conserved operator directly: $\Hs$ is the slowest local operator~\cite{Kim2015} in the span of the Pauli strings of $H_F^{(5)}$, obtained as the top eigenvector of the symmetrised one-cycle Pauli transfer matrix restricted to that span (Appendix~\ref{app:slowop}).

\emph{How much energy the initial state carries.} $E_0 = \langle\psi_0|\Hs|\psi_0\rangle$ is a sum of Pauli coefficients for a product state. For the experiments considered here, $\ket{\psi_0}$ lies in the upper part of the spectrum, so that $\beta<0$ in our sign convention.

\emph{How fast the energy changes.} Because heating is a local process, it can be measured on small systems. We compute $r(t) = \avg{\Hs}_t/E_0$ along exact statevector dynamics of connected patches of the device lattice (12 to 26 qubits) with the same gates. The ratio is nearly independent of patch size, which confirms that heating is local, and the full-lattice energy is then $E_0 r(t)$. Where the patch heating does depend on size, we extrapolate this dependence explicitly (Sec.~\ref{sec:quantinuum}).

\emph{What the thermal values are.} With $\Hs$ and its energy fixed, the remaining task is an equilibrium calculation on the full device lattice. Because thermal correlations are short ranged, local thermal values converge on small patches, and we compute them by quantum typicality~\cite{Sugiura2013} on patches around every site and every pair, by a numerical linked-cluster expansion (NLCE)~\cite{Rigol2006} over all connected clusters of up to 12 sites, or by sign-reweighted continuous-time quantum Monte Carlo (CTQMC) and stochastic series expansion (SSE)~\cite{Sandvik1999,SyljuasenSandvik2002} directly on the device lattice (Appendix~\ref{app:thermal}).

\emph{What lies outside the picture, and how we check it.} Equation~\eqref{eq:main} describes neither the transient nor any structure in the dynamics about the plateau. For these we use exact statevector dynamics of patches of up to 34 qubits, which describe early times and, where they converge in patch size, the structure of the dynamics about the plateau. To test the thermal description itself without reference to the device, we use same-system tests, in which the exact dynamics of a patch is compared with the Gibbs state of that patch's own effective Hamiltonian at that patch's own energy.

\section{Heavy-hex Floquet Ising experiment}
\label{sec:ibm}

The heavy-hex experiment is the main test case. The measured data have two components, a slowly drifting level and small oscillations about it, and we treat them with different tools that follow from the picture of Sec.~\ref{sec:protocol}. The level is thermodynamic: we predict it from the Gibbs state of $\Hs$ at the heated energy, without device input, and test every approximation in that prediction against exact dynamics. The oscillations are dynamical: no Gibbs state can produce them, so we compute them with exact dynamics of patches and check that these converge in size. The subsections below build the prediction of the level ingredient by ingredient (Secs.~\ref{sec:ibmcircuit} to \ref{sec:ibmpred}), validate it (Sec.~\ref{sec:ibmval}), and then turn to the oscillations (Sec.~\ref{sec:ibmosc}).

\begin{figure*}[t]
\includegraphics[width=\textwidth]{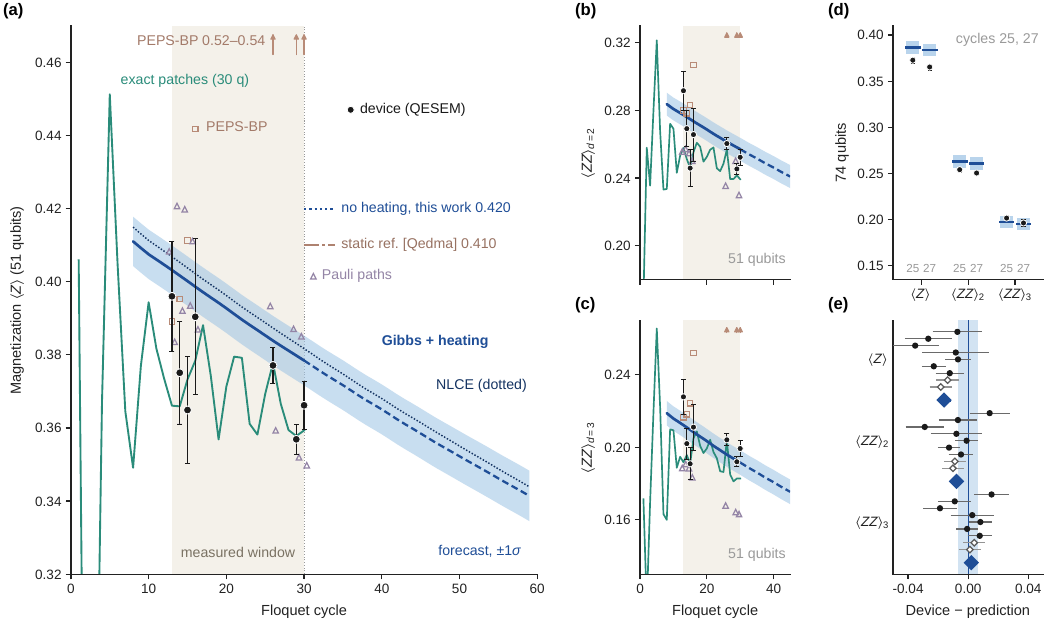}
\caption{Fit-free prediction of the heavy-hex experiment. (a) Magnetization of the 51-qubit lattice: prediction from the Gibbs state of $\Hs$ at the heated energy $E_0 r(t)$ (blue, with one-standard-deviation theory band; dashed beyond the measured cycles), NLCE evaluation of the same ensemble (dotted), exact 30-qubit patch dynamics (teal), device data (black), and classical baselines reported with the experiment (PEPS-BP, Pauli paths). Short horizontal marks at the right of the measured window: static Gibbs values without heating, from Ref.~\cite{Qedma2026} (0.410, fourth-order BCH) and from this work (0.420, $\Hs$). Shading: measured window. (b,c) $\avg{ZZ}_{d=2}$ and $\avg{ZZ}_{d=3}$. (d) 74-qubit lattice at cycles 25 and 27. (e) Residuals (device minus prediction) for all 27 data points, with inverse-variance weighted means (diamonds).}
\label{fig:plateau}
\end{figure*}

\subsection{Circuit and claim}
\label{sec:ibmcircuit}

The circuit acts on the heavy-hex connectivity of an IBM Heron processor [Fig.~\ref{fig:setup}(a)]. Each Floquet cycle consists of three layers; layer $m$ applies $R_{ZZ}(\pi/3)$ on the edge set $\mathcal{E}_m$, followed by $R_Z(\theta_z/3)$ and $R_X(\theta_x/3)$ on all qubits, with $\theta_z = 0.339$ and $\theta_x = 1.566$. Starting from $\ket{0}^{\otimes N}$, the experiment measures the magnetization $\avg{Z}$, the correlators $\avg{ZZ}_{d}$ between qubits at graph distance $d=2,3$, and the magnetization $M_{z=2}$ of the qubits with coordination number two, on lattices of 51 and 74 qubits~\cite{Qedma2026,Tracker}. The data were obtained with the QESEM error-mitigation protocol~\cite{Aharonov2025}. Besides the classical difficulty summarised in Sec.~\ref{sec:intro}, Ref.~\cite{Qedma2026} presents the late-time oscillations of the magnetization about a prethermal level, and their slow decrease with system size, as its main physical result.

\subsection{Effective Hamiltonian and negative temperature}

The first question is which operator the circuit conserves best. We quantify the quality of each candidate by how much it changes in one cycle: the leakage $L(H) = \|U_F^\dagger H U_F - H\|^2/\|H\|^2$ of the BCH Hamiltonians falls from 0.73 at first order to $1.3\times10^{-2}$ at fourth and $7.0\times10^{-3}$ at fifth order. The variational operator $\Hs$ has leakage $1.9\times10^{-3}$ ($2.0\times10^{-3}$ on the 74-qubit lattice) and overlap 0.997 with $H_F^{(4)}$ [Fig.~\ref{fig:validation}(a)]. The fifth-order Hamiltonian of the 51-qubit lattice has 1432 Pauli strings of weight at most four.

The initial state lies above the peak of the density of states [Fig.~\ref{fig:setup}(b)]: its energy is that of a Gibbs state with $\beta^* = -1.01$ (order 4) to $-1.04$ (order 5). The aligned initial state has large positive $ZZ$ energy, and at negative temperature aligned configurations are favoured, which is why the magnetization stays finite instead of decaying to zero. For comparison, Ref.~\cite{Qedma2026} obtains $\beta_{\rm eff} = 1.016$ in its convention $\rho\propto e^{+\beta H}$ and a static Gibbs magnetization $M_{\rm th}=0.410$ for the 51-qubit lattice from a fourth-order BCH Hamiltonian evaluated with a projected entangled-pair operator.

\subsection{Heating}

\begin{figure*}[t]
\includegraphics[width=\textwidth]{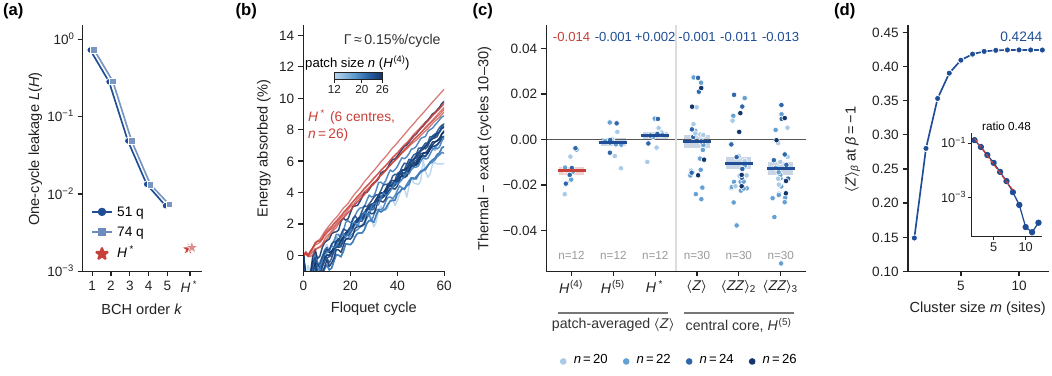}
\caption{Controls for the heavy-hex prediction. (a) One-cycle leakage of the BCH Hamiltonians and of the variational $\Hs$ on both lattices. (b) Energy absorbed along exact patch dynamics for patch sizes 12 to 26 (blue shades) and for $\Hs$ (red); the rate is about 0.15\% per cycle and nearly size independent. (c) Same-system test: thermal minus exact patch values averaged over cycles 10 to 30, for patch-averaged and central-site magnetizations and central-pair correlators, coloured by patch size. (d) NLCE for $\avg{Z}$ at $\beta=-1$ versus maximal cluster size; inset, increments.}
\label{fig:validation}
\end{figure*}

The effective Hamiltonian is conserved only approximately, so the energy that fixes the temperature drifts. We measure this drift where it can be computed exactly, on patches of the lattice. Along exact dynamics of patches with 12 to 26 qubits, after a transient of about ten cycles, $\avg{H}$ decreases by 0.11\% to 0.18\% per cycle over cycles 10 to 60, for all patch sizes and centres, with no systematic dependence on patch size beyond $n=16$ [Fig.~\ref{fig:validation}(b)]. Including the transient, $r = 0.967$, 0.952 and 0.952 at cycle 30 on 26-qubit patches for the fourth-order, fifth-order and variational definitions of the energy. The absorption is a local process and implies heat death only after several hundred cycles; the measured window, cycles 13 to 30, lies inside the prethermal plateau.

The heating matters quantitatively. Without it ($r=1$), our Gibbs magnetization is 0.396 (order 4), 0.418 (order 5) and 0.420 ($\Hs$), close to the static reference 0.410 of Ref.~\cite{Qedma2026}. With the measured $r(t)$, the predicted magnetization decreases by 0.034 to 0.039 between cycle 0 and cycle 30, depending on the Hamiltonian used. This is comparable to the difference of about 0.04 between the static reference and the late-cycle device data. The offset of the static reference is therefore mostly heating, not a failure of the thermal description.

\subsection{Prediction of the plateau}
\label{sec:ibmpred}

Evaluating Eq.~\eqref{eq:main} with $\Hs$, the variational energy and the patch-measured $r(t)$, using typicality on 20-qubit patches around every site and pair, gives the curves in Fig.~\ref{fig:plateau}. No quantity is taken from the device. On the 51-qubit lattice, averaged over cycles 26 to 30, the prediction is $\avg{Z} = 0.381$, $\avg{ZZ}_{d=2} = 0.259$ and $\avg{ZZ}_{d=3}=0.193$, against device averages of 0.367, 0.253 and 0.199. The NLCE evaluation of the same ensemble gives $\avg{Z}=0.384$, within 0.003 of typicality. Pooled over all 27 device points on both lattices, the weighted mean residuals (device minus prediction) are $-0.016$ for $\avg{Z}$, $-0.008$ for $\avg{ZZ}_{d=2}$ and $+0.002$ for $\avg{ZZ}_{d=3}$ [Fig.~\ref{fig:plateau}(e)]. The prediction thus agrees with the device to 4\% in the magnetization and 3\% in the correlators. For comparison, belief-propagation tensor networks give $\avg{Z}\approx 0.52$--0.54 at cycles 26--30. The magnetization offset of 0.016 is about 2.4 times the theory uncertainty of the prediction (0.007, which includes the validated systematic of the thermal model; Sec.~\ref{sec:ibmval}) and is correlated across data points. We have not identified its origin; it may lie in the remaining approximations of the prediction or in the device data. The full calculation for both lattices takes less than one GPU-hour.

\begin{figure*}[t]
\includegraphics[width=\textwidth]{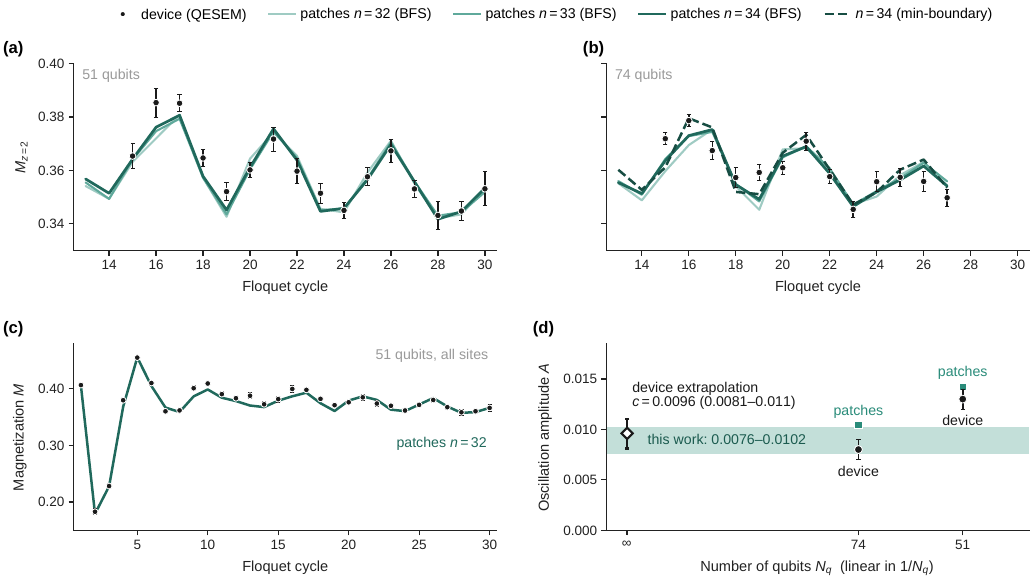}
\caption{Oscillations about the prethermal plateau from exact patches. (a) Coordination-two magnetization $M_{z=2}$ on the 51-qubit lattice: device (black, one-standard-deviation error bars) and exact statevector patches of $n=32$, 33 and 34 qubits around each coordination-two site (teal shades, breadth-first construction). (b) Same for the 74-qubit lattice, on the same vertical scale, including the minimal-boundary construction at $n=34$ (dashed). (c) Total magnetization of the 51-qubit lattice over all cycles, with $n=32$ patches around all 51 sites (the largest size run for every site). (d) Oscillation amplitude of $M_{z=2}$ versus $1/N_q$: device fits and their extrapolation $c$ from Ref.~\cite{Qedma2026} (open diamond), amplitudes of the $n=34$ patch curves, and the thermodynamic-limit range from exact periodic ladders (band). Error bars: one standard deviation as reported in Ref.~\cite{Qedma2026}.}
\label{fig:osc}
\end{figure*}

\subsection{Validation without device data}
\label{sec:ibmval}

Three approximations enter: the truncation of the effective Hamiltonian, local equilibrium, and the finite size of the thermal calculation. We tested each against exact dynamics [Fig.~\ref{fig:validation}(c,d)]. On patches of 20 to 24 qubits, the Gibbs state of the patch's own $\Hs$ or $H_F^{(5)}$ at the patch's own heated energy reproduces the patch magnetization over cycles 10 to 30 to within $+0.002$ and $-0.001$ on average, whereas $H_F^{(4)}$ is biased low by 0.014. For the central sites of patches of 20 to 26 qubits at 14 centres, the thermal magnetization is unbiased to $\pm0.005$ and the correlators to about $-0.01$; the correlator deficit shows no systematic trend between $n=20$ and $n=26$ and is limited by finite-patch temporal fluctuations of about 0.02 per centre. The NLCE converges geometrically, with increments shrinking by a factor of 0.48 per cluster site and stable to $2\times10^{-4}$ beyond nine sites [Fig.~\ref{fig:validation}(d)]. Thermal values on 20-qubit patches agree with 24-qubit patches to 0.002 in $\avg{Z}$ and 0.004 in $\avg{ZZ}_{d=3}$.

The device values depend on zero-noise extrapolation at late cycles. Simulations of the noisy circuit on 20-qubit patches with Pauli trajectories at noise amplification $\lambda=0$ to 1.5 show that the magnetization decays exponentially in $\lambda$ to within 0.5\%, so that the two-point exponential extrapolation recovers the noiseless value to within 0.003; for the correlators the extrapolation error is consistent with zero within 0.01 (Appendix~\ref{app:noise}). Noise does not make this circuit easy either: Pauli propagation with depolarizing noise at sixteen times the device error rate retains less than $10^{-3}$ of the operator weight after 16 cycles at every threshold we could afford.

\begin{figure*}[t]
\includegraphics[width=\textwidth]{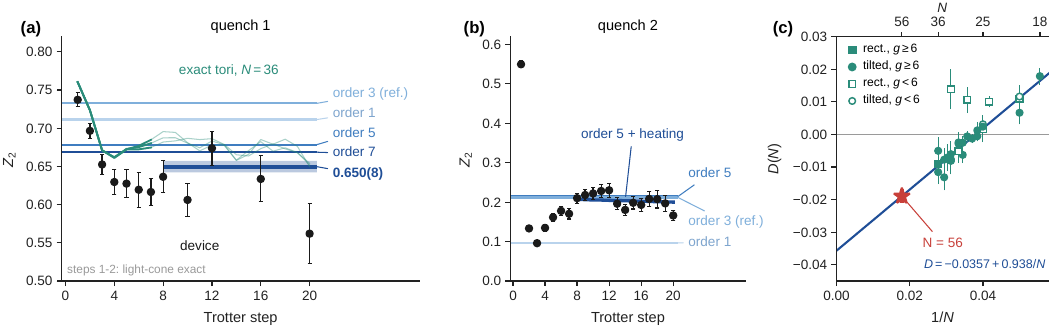}
\caption{Trapped-ion transverse-field Ising quenches on the $7\times8$ torus. (a) Quench 1: device $Z_2$ (black), exact dynamics of three 36-site tori (teal; exact for those clusters, not for the 56-site torus beyond step 2) and Gibbs values at the initial energy for BCH orders 1 (plain TFIM), 3 (the second-order-in-$dt$ reference), 5 and 7, computed by CTQMC on the full torus; blue band, final estimate including the finite-size heating offset. (b) Quench 2: device and Gibbs values for orders 1, 3 and 5, and order 5 with heating. (c) Quench 1 finite-size offset $D(N)$ between exact dynamics and the Gibbs value on the same cluster, for 29 periodic clusters with $N=18$ to 36 (filled: the 21 clusters with girth $g\ge6$ used in the fit), and the fit $D=-0.0357+0.938/N$ extrapolated to $N=56$.}
\label{fig:quantinuum}
\end{figure*}

\subsection{Oscillations about the plateau}
\label{sec:ibmosc}

A Gibbs state is stationary and cannot describe the oscillations with a period of about 4.7 cycles that Ref.~\cite{Qedma2026} resolves in the coordination-two magnetization $M_{z=2}$. These are the part of the experiment presented as new physics. Here the thermal description gives only the level, and the structure has to come from the dynamics. We computed it with exact statevector dynamics of breadth-first patches of $n$ qubits centred on each coordination-two site, retaining all gates inside the patch, for $n$ up to 34 on both lattices (Appendix~\ref{app:patches}).

On the 51-qubit lattice the patch results converge in $n$: between $n=32$ and $n=34$ the values at cycles 15, 17 and 19 change by at most 0.0016, and the agreement with the device over 13 cycles improves from $\chi^2/\mathrm{pt}=1.85$ to 1.25 (statistical errors only) [Fig.~\ref{fig:osc}(a)]. The fitted oscillation amplitude is $1.42\times10^{-2}$, against $1.28(14)\times10^{-2}$ on the device. On the 74-qubit lattice, with a different edge colouring, the level of $M_{z=2}$ converges onto the device (mean difference over cycles 15 to 27 below $10^{-3}$) and two patch constructions agree to an rms of 0.003, but a residual pattern at cycles 15 to 19 remains: $\chi^2/\mathrm{pt}$ is 3.4 with statistical errors only and 1.6 ($p=0.08$) when the spread between patch constructions is included as a truncation systematic [Fig.~\ref{fig:osc}(b)]. The model amplitude, 0.010 to 0.013, is somewhat larger than the device value $0.0083(13)$.

Ref.~\cite{Qedma2026} extrapolates the oscillation amplitude to a nonzero value $c=9.6\times10^{-3}$ (68\% interval $8.1$--$11\times10^{-3}$) in the thermodynamic limit. Exact patches of periodic heavy-hex ladders with device-like colourings, whose bulk amplitude is flat for $n\ge30$, give $c$ between $7.6\times10^{-3}$ and $10.2\times10^{-3}$ [Fig.~\ref{fig:osc}(d)], consistent with that extrapolation. Within $M_{z=2}$, the oscillation is carried by coordination-two sites on the lattice boundary. In the $n=34$ patches (fits with fixed period 4.7 over cycles 15 to 27), the 21 sites of the three seven-site boundary chains oscillate with amplitude 0.031 on both lattices and the sites of the five-site boundary chains with 0.011 to 0.012, whereas isolated coordination-two sites in the bulk have amplitudes below $10^{-3}$. The seven-site chains comprise the same 21 sites on both lattices, so their share of the coordination-two sites falls from 21/41 to 21/58. This dilution accounts for the decrease of the $M_{z=2}$ amplitude from 51 to 74 qubits: reweighting the 74-qubit site traces with the 51-qubit site fractions raises the amplitude from 0.010 to 0.015, the value on the 51-qubit lattice. The oscillatory structure is therefore a genuine feature of the ideal dynamics, which the device resolves correctly, and it is reproduced classically by exact patches at a cost of GPU-days.

\begin{figure*}[t]
\includegraphics[width=\textwidth]{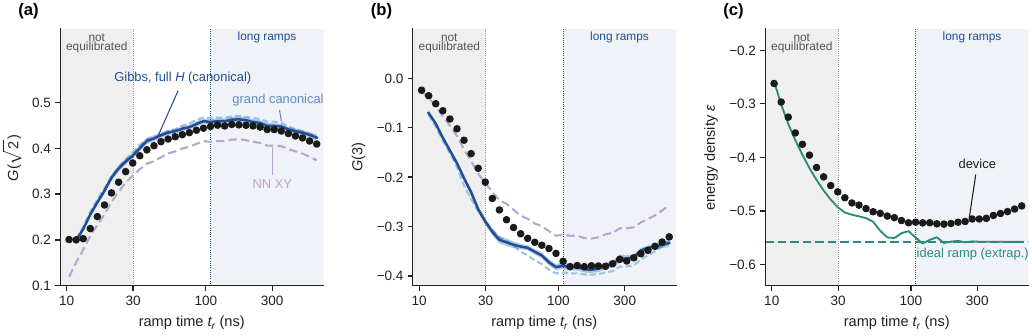}
\caption{Analogue XY ramps on 65 qubits. (a) $G(\sqrt2)$ and (b) $G(3)$ versus ramp time: device (black), canonical Gibbs state of the full device Hamiltonian at the measured energy (blue band), grand-canonical variant (dashed), and nearest-neighbour XY model (muted). Shading marks the long-ramp window $t_r\ge108$\,ns. (c) Measured energy density versus ramp time and the end energy of exact ideal ramps (teal; $4\times L$ strips extrapolated to 65 sites).}
\label{fig:google}
\end{figure*}

\section{Trapped-ion transverse-field Ising quench}
\label{sec:quantinuum}

The trapped-ion experiment tests the approach on a different platform and in a regime that is less forgiving than the heavy-hex circuit. The low-order effective Hamiltonian used as a reference in the experimental paper turns out to be insufficient for one of the two quenches, and the heating depends on system size, so that both ingredients of Eq.~\eqref{eq:main} have to be computed with care. With effective Hamiltonians of up to ninth order, Gibbs values computed directly on the 56-qubit torus, and a size-dependent heating correction extrapolated from exact dynamics of smaller clusters, the prediction reproduces one quench within the device uncertainty and the other to 1.4 standard deviations.

The Quantinuum experiment~\cite{Haghshenas2026} applies symmetric Trotter steps $U = e^{-iaX}e^{-ibZZ}e^{-iaX}$ with $a=b=0.25$ to two product states on a $7\times8$ periodic square lattice of 56 qubits; it is the Trotterised transverse-field Ising model $H = \sum ZZ + 2\sum X$ with step $dt=0.25$. We consider the squared magnetization density $Z_2 = \avg{(\sum_i Z_i)^2}/N^2$ at Trotter steps 8 to 20 for the two initial states (``quench 1'' and ``quench 2''), using the published raw data. The authors compare their late-time data with a Gibbs ensemble of a second-order effective Hamiltonian; the circuits were described as reaching time scales that severely challenge classical simulation, and a matrix-product-state calculation with a problem-specific rescaling was subsequently reported to reproduce them~\cite{Mandra2025}.

Because the splitting is symmetric, even BCH orders vanish. We computed $H_F^{(k)}$ for $k=1,3,5,7,9$ with exact rational coefficients. The effective Hamiltonians are not sign-free in any uniformly rotated basis, but the sign problem in the $Z$ basis is mild at the relevant temperatures, with average signs of 0.14 to 0.35 on the full torus. We therefore computed Gibbs values by sign-reweighted CTQMC directly on the $7\times8$ torus, with no finite-size extrapolation of the thermal part (Appendix~\ref{app:thermal}). The CTQMC was validated against exact diagonalization and against typicality on tori of 20 to 30 sites (48 comparisons, $\chi^2/\mathrm{pt}$ 0.3 to 0.6).

\emph{Quench 2.} The plain transverse-field Ising Gibbs state gives $Z_2=0.097$, against the device value $0.202(4)$, and is excluded. The order-3 and order-5 Gibbs values on the full torus are $0.2118(5)$ and $0.2145(7)$, with $\chi^2/\mathrm{pt}$ of 1.86 and 2.10 over 13 Trotter steps; including the heating measured on $5\times6$ tori gives $\chi^2/\mathrm{pt}=1.27$ ($p=0.22$) [Fig.~\ref{fig:quantinuum}(b)]. The order-3 result corresponds to the reference used in Ref.~\cite{Haghshenas2026}; our contribution here is a finite-size-exact, parameter-free evaluation, which shows that the agreement does not rely on an approximate finite-size correction.

\emph{Quench 1.} Here the low-order reference fails. At order 3 the Gibbs value is 0.733, compared with the device value 0.631(11). Higher orders converge downward: 0.679 (order 5), 0.669 (order 7) and 0.661 (order 9, larger statistical error) [Fig.~\ref{fig:quantinuum}(a)]. A same-cluster test on 29 periodic clusters of 18 to 36 sites (7 rectangles and 22 tilted tori) shows that the remaining difference is physical heating whose size depends on $N$: the offset $D(N)$ between the exact dynamics averaged over steps 8 to 20 and the order-7 Gibbs value on the same cluster follows $D=-0.0357+0.938/N$ for the 21 clusters with girth $g\ge6$ ($\chi^2/\mathrm{dof}=0.49$) and does not depend on the girth of the cluster at fixed $N$ [Fig.~\ref{fig:quantinuum}(c)]. Extrapolated to $N=56$, the prediction is $0.650\pm0.008$ (statistical 0.002, extrapolation form 0.005, BCH truncation 0.005), against $0.631(11)$ on the device: $\chi^2/\mathrm{pt}=2.03$ ($p=0.07$), a 1.4-standard-deviation difference in the plateau mean. Physical bounds on the heating fraction bracket the prediction between 0.629 and 0.658. We note that the choice of a $1/N$ form for $D$ was made after inspecting cluster data, not device data, and that this result rests on an extrapolation from 36 to 56 sites; it is less direct than quench 2.

\section{Analogue XY simulator}
\label{sec:google}

The analogue XY experiment tests the approach in continuous time, with a device Hamiltonian that contains many small terms and with noise that adds energy during the evolution. Here the energy cannot be predicted from first principles, so we ask a narrower question: given the energy measured in each run, are the correlators those of the Gibbs state of the device Hamiltonian? For long ramps they are, to within 3\%, which makes the correlators a thermometer for the energy that noise adds; for shorter ramps, and for two further data sets discussed at the end of this section, they are not.

The Google experiment~\cite{Andersen2025} ramps a 65-qubit array of transmons with nearest-neighbour XY coupling $g/2\pi=20$\,MHz from a N\'eel state (Figs.~3 and 4 of Ref.~\cite{Andersen2025}), for ramp times $t_r$ between 12 and 626\,ns, and measures equal-time correlators $G(r)$ from raw bitstrings, which are publicly available. Its beyond-classical claim rests on cross-entropy benchmarking of a separate sampling task; we do not address that claim. We ask whether the measured correlators after long ramps are those of the canonical Gibbs state of the device Hamiltonian at the measured energy density.

The device Hamiltonian contains, besides the nearest-neighbour XY coupling, density--density, density-assisted hopping, next-nearest-neighbour hopping and three-site terms of a few to twenty percent of $g$, which we took from the supplementary information of Ref.~\cite{Andersen2025}. We developed a directed-loop SSE~\cite{SyljuasenSandvik2002} for this Hamiltonian, which is sign-free in the relevant frame, with an exact estimator for off-diagonal correlators at any distance, and validated it against exact diagonalization. Gibbs states were computed on the exact 65-site cluster of the device in the canonical ensemble (fixed excitation number, as conserved by the dynamics), at the energy density $\varepsilon$ measured in each run.

For ramps with $t_r\ge 108$\,ns the canonical Gibbs state reproduces $G(\sqrt2)$, $G(2)$, $G(\sqrt5)$ and $G(3)$ with $\chi^2/N$ of 2.9, 1.5, 0.7 and 0.7 over 16 ramp times [Fig.~\ref{fig:google}(a,b)]; at $t_r=154$\,ns, for example, $G(\sqrt2)$ is 0.452(1) on the device and 0.462(6) in the Gibbs state, and $G(3)$ is $-0.381(1)$ and $-0.387(7)$. The nearest-neighbour XY model alone misses by 7 to 8\% ($\chi^2/N$ of 300 to 530), so the comparison resolves the additional terms of the device Hamiltonian. The grand-canonical ensemble is disfavoured by 3 to 5 standard deviations, as expected for a dynamics that conserves the excitation number.

This agreement uses one number from each run, the measured energy. Exact ramps of the ideal Hamiltonian on $4\times5$ and $4\times6$ strips, extrapolated in $1/N$ to the 65-site array, end at $\varepsilon\approx-0.558$ for long ramps (the $4\times6$ strip alone gives $-0.568$), below the device values of $-0.49$ to $-0.52$ [Fig.~\ref{fig:google}(c)]. Within the caveat that narrow strips are gapped and nearly adiabatic, the device therefore relaxes to the Gibbs state of its own Hamiltonian at an energy raised by noise, and the long-ramp correlators act as a thermometer for that energy. Short ramps ($t_r<30$\,ns) and intermediate ramps (40 to 100\,ns), during which coarsening is incomplete, deviate from the Gibbs state, as expected.

Two further comparisons with the same data release agree less well, and we do not resolve them here. For the long ramps ($t_r\ge100$\,ns) of Fig.~4 of Ref.~\cite{Andersen2025} with $n_0\ge1$, which reach higher energy densities, the device correlators are on average 6\% to 9\% weaker than the canonical Gibbs values, with $\chi^2/N$ of 7 to 12 over 120 points per correlator. For the quench from a dimer state on a 64-qubit array at $g/2\pi=10$\,MHz (Fig.~5 of Ref.~\cite{Andersen2025}), with the Gibbs state computed on the exact 64-site cluster at the measured initial energy, the correlators $G(\sqrt2)$ to $G(3)$ averaged over $t=15$ to 30\,ns are 10\% to 15\% weaker than predicted, a deviation of 3.6 to 6.8 standard deviations.

\section{Discussion}
\label{sec:discussion}

The three experiments show that, inside their prethermal windows, late-time local observables follow from a fit-free thermodynamic calculation. We now discuss why this works, where it fails, how it relates to rigorous results, and what it implies for experiments that aim at a quantum advantage.

\emph{Why approximate dynamics struggles and thermodynamics does not.} The heavy-hex data make the argument of Sec.~\ref{sec:intro} quantitative. After local equilibration, every region of the pure state is entangled with the rest of the system at the thermal entropy density of a state with $|\beta|\approx1$. A projected entangled-pair state of fixed bond dimension cannot represent this volume-law entanglement, and truncation produces a state of lower entropy; in the heavy-hex experiment, the tensor-network magnetization indeed lies above the device value, as for a state at larger $|\beta|$. Pauli-path methods face the corresponding problem in the Heisenberg picture, since the evolved observable spreads over strings of growing weight and truncation discards weight that carries the conserved energy. The reduced density matrix of a region is nevertheless close to that of a Gibbs state with short-range correlations. Computing that mixed state directly, rather than the pure state or the full operator, removes the entanglement barrier: in the heavy-hex case, thermal values on 20-qubit patches agree with 24-qubit patches to 0.002, whereas exact dynamics needs 34-qubit patches to converge.

\emph{Where the description fails.} Equation~\eqref{eq:main} applies only after local equilibration and before heat death, and only when the energy is the only relevant slow quantity. Before equilibration, the transient has to come from exact patches or other dynamical methods; for the heavy-hex circuit, local equilibration takes about 10 cycles. As a negative control, we applied the method to quantum annealing experiments with slow freeze-out~\cite{King2025}, where it is expected to fail. We find that the Gibbs state of the problem Hamiltonian at the measured final energy overestimates the spin-glass order parameter in all 44 size and annealing-time cells we tested, by factors of 1.04 to 2.7, with a discrepancy that grows with system size; exact dynamics shows that the state leaves the Gibbs manifold right after the critical point (Appendix~\ref{app:dwave}). In the analogue XY ramps above, the Gibbs state fails for short and intermediate ramps, during coarsening. For low-temperature magnon spectroscopy~\cite{Google2026magnon}, coherent long-wavelength modes are not captured by a local equilibrium description. Finally, the description says nothing about echo or out-of-time-order quantities, which no Gibbs state carries. These failures are informative: they mark the regimes, slow relaxation, coherent modes and non-thermal observables, in which classical methods must follow the dynamics itself.

\emph{Relation to rigorous results.} The rigorous guarantees available for efficient classical simulation of Gibbs states cover inverse temperatures $|\beta|$ between about $3\times10^{-4}$ and $6\times10^{-3}$ for the heavy-hex Hamiltonian~\cite{Kuwahara2020,Harrow2020,Bakshi2024}, and the rigorous prethermalization bounds require drive frequencies well above those used~\cite{Abanin2017,Kuwahara2016,Mori2016}. Short-time cluster expansions are rigorous only up to a constant time~\cite{WildAlhambra2023}. Our results are therefore empirical. The convergence we observe at $|\beta|\approx1$, in heating, in patch size and in the linked-cluster expansion, indicates that these bounds are far from tight for such circuits, but establishing this rigorously remains open.

\emph{Implications for advantage experiments.} Reaching late times on a large lattice is not sufficient evidence of an advantage in simulating dynamics, because late-time local observables of a prethermalizing system are fixed by a small number of classically computable quantities. An experiment that aims at such an advantage should report the local equilibration time, the heating time and the locality of the measured observable, and show that its data lie outside the window in which a calculation of the type described here determines them. The tools for this check are the ones used here: a high-order effective Hamiltonian, exact patch dynamics for the energy absorption, and a thermal calculation on the device lattice, all at modest cost.

\begin{acknowledgments}
This work was supported by the National Natural Science Foundation of China (NSFC) under Grant No.~62372314, the Research Grants Council of the Hong Kong Special Administrative Region, China (Project No.~T41-517/25-N), and HK PolyU Research Grant (No.~A0064486). The experimental part of this work was supported by The Centre for Large AI Models (CLAIM) of The Hong Kong Polytechnic University. We also thank Ren Da, Marco Bettoni, and the PolyU Industrial Center for their support. We thank the authors of Refs.~\cite{Qedma2026,Haghshenas2026,Andersen2025} for making their data publicly available.
\end{acknowledgments}

\section*{Data and code availability}
Device data were taken from the Quantum Advantage Tracker~\cite{Tracker} and from the public data releases of Refs.~\cite{Haghshenas2026,Andersen2025,King2025}. Source data for all figures and the code for all calculations will be made available in a public repository upon publication.

\appendix

\section{Graded BCH expansion}
\label{app:bch}

Each gate has the form $e^{-i\theta P/2}$ for a Pauli string $P$. Consecutive mutually commuting gates are merged into blocks, so that a cycle reads $U_F = e^{X_m}\cdots e^{X_1}$ with $X_j = -iA_j$ and $A_j$ a sum of commuting Pauli strings with real coefficients. Assigning each block degree one in a formal parameter $\epsilon$, $X_j\to\epsilon X_j$, we compute $\log U_F$ by repeated two-factor BCH steps, $\log(e^Xe^Y) = X+Y+\tfrac12[X,Y]+\tfrac1{12}([X,[X,Y]]-[Y,[X,Y]])-\tfrac1{24}[Y,[X,[X,Y]]]+\dots$, keeping all terms of total degree at most $k$ and discarding higher ones at every step. This makes the truncation consistent order by order; the error of $e^{-iH_F^{(k)}}$ relative to $U_F$ scales as $\epsilon^{k+1}$, which we verified on random Pauli sums. Operators are stored as dictionaries of Pauli strings with complex coefficients and nested commutators are evaluated with the Pauli algebra. For the heavy-hex circuit, the second-order term is
\begin{equation}
H^{(2)} = 3ab\sum_i Y_i + ac\sum_{(j,k)} w_{jk}\,(Y_jZ_k+Z_jY_k),
\end{equation}
with $a=\theta_x/6$, $b=\theta_z/6$, $c=\pi/6$ and $w_{jk}=-1,+1,+3$ for edges of colour 1, 2 and 3; the first-order term is the mixed-field Ising Hamiltonian $\tfrac{\theta_x}{2}\sum X_i+\tfrac{\theta_z}{2}\sum Z_i+\tfrac{\pi}{6}\sum ZZ$. For the symmetric Trotter step of the trapped-ion experiment all even orders vanish, and orders up to 9 were computed with exact rational coefficients.

\section{Variational quasi-conserved operator}
\label{app:slowop}

For $H = \sum_a h_aP_a$ in a basis of Pauli strings, $\|U_F^\dagger HU_F-H\|^2 = 2\|H\|^2-2h^{\mathsf T}Kh$, with $K_{ab}=2^{-N}\mathrm{Tr}(P_aU_F^\dagger P_bU_F)$ and the normalised Hilbert--Schmidt norm. Minimising the leakage at fixed norm is a Rayleigh-quotient problem for the symmetric part of $K$. We computed products $K_{\rm sym}h$ by propagating $H$ exactly through one cycle forwards and backwards with a GPU Pauli-propagation code and projecting onto the basis, and found the top eigenvector by Lanczos iteration. The basis is the support of $H_F^{(5)}$ (1432 strings for 51 qubits). The eigenvector with the largest overlap with $H_F^{(4)}$ was rescaled to the norm of $H_F^{(4)}$; the next eigenvector has leakage $8.5\times10^{-3}$ and overlap 0.005 with $H_F^{(4)}$, so the choice is unambiguous. For patch tests, the slowest operator of the patch circuit itself was computed in the same way.

\section{Thermal calculations}
\label{app:thermal}

\emph{Typicality.} For a patch of $n$ qubits we drew Gaussian random states $\ket{r}$ and evolved $e^{\tau H/2}\ket{r}$, $\tau=-\beta$, in steps of 0.05 by a tenth-order Taylor expansion, recording $\avg{H}$, $\avg{Z_i}$ and $\avg{Z_iZ_j}$; contributions of different random states were combined as a ratio of sums~\cite{Sugiura2013}. For the lattice prediction, the local energy $e_i(\beta) = \sum_{t\ni i}c_t\avg{P_t}_\beta/|t|$, where $|t|$ is the weight of string $t$, and $\avg{Z_i}$ were computed at the centre of a 20-qubit breadth-first patch around each site, and correlators on patches grown from both sites of each pair; $\beta(t)$ solves $\sum_ie_i(\beta) = E_0r(t)$. Two random states per patch were used for the lattice calculation and 8 or 16 for validation; with two states the lattice magnetization changes by 0.004 between independent seeds.

\emph{Linked-cluster expansion.} All connected induced subgraphs of the 51-qubit graph with up to 12 sites (11{,}500 clusters) were diagonalized exactly on GPUs, and cluster weights were obtained by inclusion--exclusion over subclusters~\cite{Rigol2006}. The magnetization at $\beta=-1$ is stable to $2\times10^{-4}$ for maximal cluster sizes 9 to 12.

\emph{Sign-reweighted CTQMC.} For the trapped-ion experiment, $H_F^{(k)}$ was written as $-H_F = D + V$ with $D$ diagonal in the $Z$ basis and $V$ off-diagonal, and the partition function was sampled in continuous imaginary time with the absolute values of the vertex weights, measuring $\avg{\mathrm{sgn}}$ and sign-weighted estimators of the energy and of $\avg{Z^2}$. The energy matching $\avg{H_F}_\beta = E_0$ (or $E_0+\Delta E(t)$) used local cubic fits in $\beta$ with an accuracy better than $10^{-3}$. A sweep-length bias found during development on $3\times4$ clusters was removed before production. Statistical errors on the $7\times8$ torus are $0.0007$ to $0.0011$, below one third of the device uncertainty.

\emph{SSE for the XY simulator.} The full device Hamiltonian was packed into three-site path units with heat-bath exit probabilities in a directed-loop SSE~\cite{SyljuasenSandvik2002}. Off-diagonal correlators were measured with an auxiliary-vertex estimator, $Z_1/Z_0 = \beta\lambda\avg{O}$, which is exact for any auxiliary weight $\lambda$ and works in both the canonical and grand-canonical ensembles. The code was validated against dense exact diagonalization on a $4\times3$ cluster for all nearest-neighbour and longer-range $XX$ and $ZZ$ correlators and the plaquette $XXXX$ (standardised rms deviation 1.0 to 1.2). Gibbs curves were interpolated to each measured $\varepsilon$; errors combine SSE statistics with the slope times the device uncertainty of $\varepsilon$.

\section{Exact patch dynamics}
\label{app:patches}

Statevectors of up to 34 qubits were evolved on up to four GPUs in single precision (double precision up to 30 qubits), with fused single-qubit gate layers and one diagonal kernel per $R_{ZZ}$ layer; gates crossing the patch boundary were omitted. Results were validated against independent implementations to $10^{-7}$ (single) and $10^{-16}$ (double precision). Two patch constructions were used for the oscillation analysis: breadth-first growth from the central site, and a minimal-boundary variant. Lattice averages of $M_{z=2}$ use one patch per coordination-two site (41 sites on the 51-qubit lattice, 58 on the 74-qubit lattice). The thermodynamic-limit amplitude was obtained from periodic heavy-hex ladders with six device-like colourings, using the bulk cell; its value is flat for $n\ge30$ in both constructions, and the difference between constructions and colourings ($\pm0.002$) is included in the quoted range. For the trapped-ion experiment, exact dynamics of periodic clusters of up to 36 sites was computed on CPUs in parity sectors and validated against independent dense statevector codes to $10^{-7}$.

\section{Noisy simulations and error mitigation}
\label{app:noise}

Noisy circuits on 20-qubit patches were simulated with batched Pauli trajectories: after each $R_{ZZ}$ gate a uniformly random non-identity two-qubit Pauli error occurs with probability $\lambda e_2$, $e_2=2.7\times10^{-3}$, and after each single-qubit gate a random Pauli error with probability $\lambda e_1$, $e_1=2\times10^{-4}$. With 4096 trajectories per noise level and three centres, the patch magnetization at cycle 30 is 0.2898, 0.2355, 0.1907 and 0.1550 for $\lambda = 0$, 0.5, 1 and 1.5, with successive ratios 0.813, 0.810 and 0.813, i.e. exponential in $\lambda$ to better than 0.5\%. For correlators, the extrapolation error over three centres and three late cycles scatters by $\pm0.01$ around zero, consistent with the statistical uncertainty. Pauli propagation of the noisy circuit was performed in the Heisenberg picture with depolarizing noise included gate by gate and coefficient truncation after every gate.

\section{Quantum annealing: a predicted failure}
\label{app:dwave}

The quantum-annealing experiment of Ref.~\cite{King2025} evolves spin glasses under $H(s) = \Gamma(s)H_D + J(s)H_P$, with $H_D=-\sum_iX_i$, $H_P=\sum_{i<j}J_{ij}Z_iZ_j$ and $s=t/t_a$, from the ground state of $H_D$ to $\Gamma(1)=0$, and reads out in the $Z$ basis. We used the published annealing schedule, correlations and samples, and the published instances (20 per lattice and size, with random couplings), which we regenerated with the published generators and checked against the released couplings. Exact statevector dynamics of 16 spins with this schedule reproduces the matrix-product-state ground truth of Ref.~\cite{King2025} to a correlation error $\epsilon_c = \|c-c_{\rm GT}\|/\|c_{\rm GT}\| = 0.005$, against 0.068 for the device.

The prediction is the classical Gibbs state of $H_P$ at the inverse temperature $\beta^*$ for which $\avg{H_P}_{\beta^*}$ equals the measured final energy; as for the XY simulator, the energy is the only device input. Gibbs states were sampled by parallel tempering, validated against exact enumeration for $N\le24$ (energy to $3\times10^{-3}$ per spin, all pair correlations to 0.023). The comparison rules and an a-priori domain indicator were fixed before any Gibbs value was compared with data. The indicator compares the number of transverse-field spin flips available after the critical point, $\phi_\Gamma = 2\pi t_a\int_{s_c}^1\Gamma(s)\,ds$ (1.24 at $t_a=7$\,ns and 3.55 at 20\,ns, with $s_c=0.387$), with the Metropolis relaxation time at $\beta^*$ (9 to 44 sweeps at 7\,ns and 360 to 4300 sweeps at 20\,ns); it placed every cell of the data outside the domain of Eq.~\eqref{eq:main}.

\begin{table}[t]
\caption{Quantum annealing: ratio of the Gibbs to the device spin-glass order parameter $\avg{q^2}$ and Binder-cumulant excess $\Delta U$ at annealing times of 7 and 20\,ns, 20 instances per cell. Errors of the ratio: bootstrap over instances; errors of $\Delta U$: 0.01 to 0.04.}
\label{tab:dwave}
\begin{ruledtabular}
\begin{tabular}{lrcccc}
Lattice & $N$ & \multicolumn{2}{c}{$\avg{q^2}_{\rm Gibbs}/\avg{q^2}_{\rm QPU}$} & \multicolumn{2}{c}{$\Delta U$} \\
 & & 7\,ns & 20\,ns & 7\,ns & 20\,ns \\
\hline
square & 16 & 1.21(3) & 1.04(4) & $+0.16$ & $+0.08$ \\
 & 36 & 1.42(3) & 1.47(3) & $+0.21$ & $+0.30$ \\
 & 64 & 1.52(2) & 1.61(7) & $+0.16$ & $+0.30$ \\
 & 144 & 1.62(5) & 2.39(21) & $+0.10$ & $+0.37$ \\
 & 324 & 1.72(3) & 2.39(8) & $+0.06$ & $+0.25$ \\
cubic dimer & 24 & 1.26(4) & 1.12(3) & $+0.12$ & $+0.11$ \\
 & 54 & 1.59(5) & 1.47(4) & $+0.18$ & $+0.27$ \\
 & 432 & 1.99(8) & 2.73(26) & $+0.07$ & $+0.32$ \\
diamond & 18 & 1.21(3) & 1.14(4) & $+0.17$ & $+0.14$ \\
 & 50 & 1.51(4) & 1.44(7) & $+0.22$ & $+0.30$ \\
 & 72 & 1.71(5) & 1.62(7) & $+0.23$ & $+0.36$ \\
\end{tabular}
\end{ruledtabular}
\end{table}

\emph{Large sizes.} With $q$ estimated from overlaps of independent samples of the same instance, identically for device and Gibbs samples, the Gibbs state overestimates $\avg{q^2}$ in all 44 cells (11 lattice sizes, $t_a = 7$, 10, 14 and 20\,ns), by factors of 1.04 to 2.73, and the Binder cumulant by $\Delta U = +0.06$ to $+0.37$ (Table~\ref{tab:dwave}). At fixed annealing time the ratio does not decrease with $N$ in any lattice; at 20\,ns it reaches 2.4 to 2.7 at 324 and 432 spins.

\emph{Against the ground truth.} For the ensembles with a converged matrix-product-state ground truth, the correlation error of the Gibbs state at the ground-truth energy is 4.4 to 27 times the device's own error in 33 of 34 ensemble and annealing-time cells; the remaining cell, the fastest anneal (1\,ns, near-paramagnetic, $\beta^*=0.43$), is marginal (1.7 times). The failure is therefore not caused by device noise. Even a fitted temperature leaves errors of 3 to 20 times the device error, and 87\% to 96\% of the error lies in pairs that are not coupled: at equal energy, the Gibbs state has longer-range correlations than the annealed state, whose correlation length is limited by freeze-out.

\emph{Exact dynamics.} For 16 to 20 spins (five instances per cell), we compared the instantaneous state $\ket{\psi(s)}$ with the Gibbs state of $H(s)$ at its own energy along the anneal. For $t_a\ge4$\,ns the two agree ($\epsilon_c = 0.08$ to 0.10) in the paramagnetic phase before the critical point and separate immediately after it ($\epsilon_c = 0.15$ to 0.45). No freeze-out point rescues the description: the best choice of $s$ still gives $\epsilon_c = 0.16$ to 0.42 at $t_a = 1$ to 20\,ns. The experiment thus lies outside the window of Eq.~\eqref{eq:main}, as the indicator predicted.

\bibliography{refs}

\end{document}